\documentclass[journal]{IEEEtran}

\usepackage{amsmath,amsfonts,amssymb,amsthm}
\usepackage{bm}
\usepackage{graphicx}
\usepackage{booktabs}
\usepackage{cite}
\usepackage[T1]{fontenc}
\usepackage{microtype}
\usepackage[hidelinks]{hyperref}

\newtheorem{proposition}{Proposition}
\newtheorem{theorem}{Theorem}
\theoremstyle{remark}
\newtheorem{remark}{Remark}

\newcommand{\Ybus}{\bm{Y}_{\mathrm{bus}}}

\newcommand{\midop}{\operatorname{mid}}
\newcommand{\clip}{\operatorname{clip}}

\begin{document}

\title{A Generalized Finite-Element Formulation of Steady-State Power Flow Across Devices, Power Plants, and Recursive Subnetworks}

\author{Tianshi~Cheng,~\IEEEmembership{Member,~IEEE,}
        and~Venkata~Dinavahi,~\IEEEmembership{Fellow,~IEEE}%
\thanks{This work was supported by the Natural Sciences and Engineering Research Council of Canada (NSERC) and Mitacs.}%
\thanks{The authors are with the Department of Electrical and Computer Engineering, University of Alberta, Edmonton, AB T6G 2V4, Canada (e-mail: tcheng1@ualberta.ca; dinavahi@ualberta.ca).}}

\maketitle

\begin{abstract}
Steady-state AC power flow traditionally models controls and operating limits through bus classifications (PQ, PV, Slack) and auxiliary buses. This paper presents a generalized finite-element power-flow (GFEM-PF) formulation that restores the primary modeling unit to physical devices and substructures across both smooth Newton iterations and nonsmooth continuation. Every busbar acts as a passive Kirchhoff Current Law (KCL) junction carrying polar voltage coordinates $x_i = [\theta_i, |V_i|]^\top$, while each element---transformers, generating stations, grid-forming (GFM) voltage-source converters (VSCs), battery storage, and recursive subnetworks---encapsulates its internal states, control laws, and inequality limits inside a local semismooth complementarity system. Static condensation exports a consistent terminal tangent to the host network through zero-fill-in diagonal stamps and on-demand coordination borders. For GFM converters sharing island-wide active power, consistent condensation yields the constraint-dependent effective participation sensitivity $w_i^{\mathrm{eff}} = \partial P_i / \partial \rho$ and active--reactive cross-coupling $\partial Q_i / \partial \rho$ directly in the global Jacobian without altering sparsity. Combined with adjacent-face box-complementarity transitions, event-bordered recursive continuation, pure-matrix DC cold-start, and second-order local subgrid equivalents, GFEM-PF is validated from IEEE 39/118/300 and 1,750-bus SimBench 2034 networks up to the 70,000-bus ACTIVSg70k grid (11 iterations, 1.65 s cold start, 3,542 simultaneous reactive limits, zero KKT violations), achieving $<10^{-12}$ global/Kron parity and zero symbolic rebuilds across switching.
\end{abstract}


\section{Introduction}
\label{sec:intro}

\begin{figure}[!t]
  \centering
  \includegraphics[width=0.81\columnwidth]{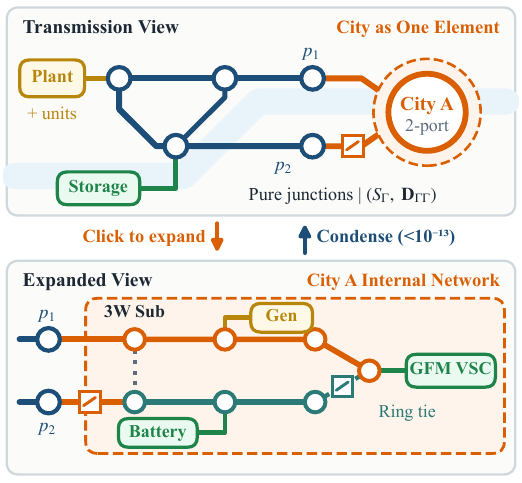}
  \caption{\textbf{Multi-scale element abstraction.} Top: on a transmission network, a power plant, a storage unit, and City~A attach to passive KCL junctions through finite terminals. Bottom: expanding City~A reveals its internal substations, feeders, converter, battery, and switches under the same terminal port law $(S_\Gamma, \bm{D}_{\Gamma\Gamma})$.}
  \label{fig:scale_element}
\end{figure}

\begin{figure*}[!t]
  \centering
  \includegraphics[width=0.95\textwidth]{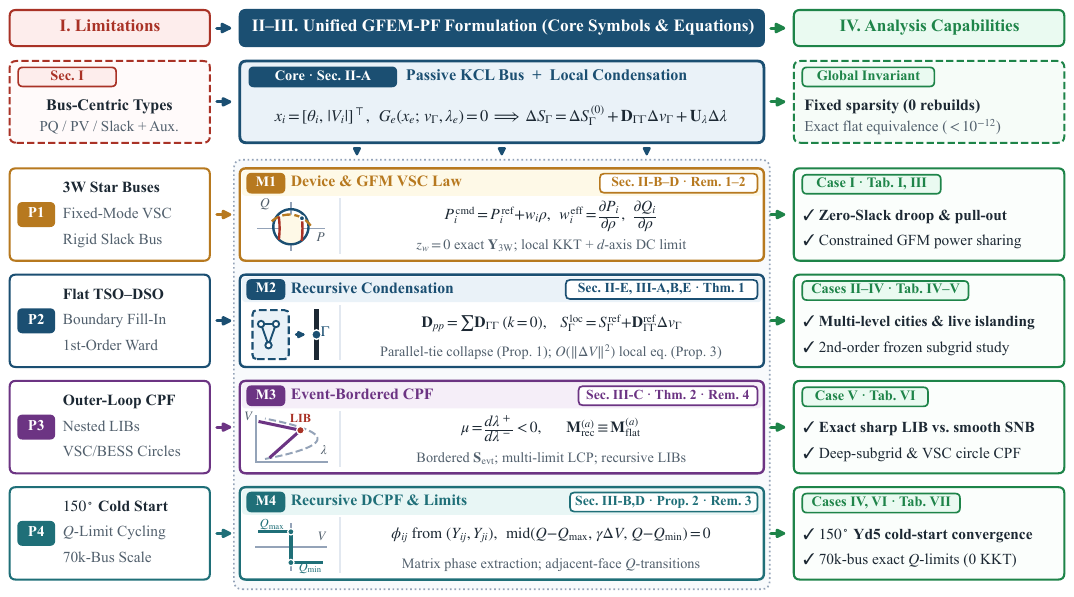}
  \caption{Paper roadmap linking open limitations in bus-centric power flow (P1--P4) to the unified GFEM-PF formulation (core symbols and equations in Sections~\ref{sec:gfem}--\ref{sec:condensation}) and the resulting analytical capabilities (Section~\ref{sec:cases}).}
  \label{fig:paper_roadmap}
\end{figure*}

In structural finite-element analysis (FEA)~\cite{guyan1965reduction} and electromagnetic transient (EMT) simulation~\cite{dommel1969emtp, cheng2023ecsgrid}, modeling is organized at the scale of physical devices and substructures. Each apparatus or subsystem retains its internal states, control loops, and operating limits, exposing only a terminal relation to passive connection nodes where currents or forces balance. In contrast, steady-state AC power-flow formulations~\cite{tinney1967newton, stott1974review, zimmerman2011matpower, milano2010, thurner2018pandapower} have historically anchored modeling at the bus level through static classifications (PQ, PV, Slack) and auxiliary internal nodes.

Bus-level classification is compact for fixed transmission snapshots, but becomes restrictive when multiple heterogeneous assets share a busbar or change operating regimes during interactive simulation (Fig.~\ref{fig:scale_element}). Co-located generators and reactive compensators require bus reclassification or outer $Q$-limit loops~\cite{popovic1992, pirnia2013}; three-winding transformers introduce auxiliary star buses that become ill-conditioned at zero winding impedance; grid-forming (GFM) voltage-source converters (VSCs) and battery storage couple active and reactive power across valve-current, modulation-voltage, IEEE~1547 droop~\cite{ieee1547_2018}, and DC-power envelopes~\cite{beerten2012vsc, lasseter2020gfm}; fixed angle clamps ($\theta_0{=}0$) do not represent autonomous islanding~\cite{abdelaziz2013microgrid} or reference-machine pull-out; outer-loop continuation power flow (CPF)~\cite{ajjarapu1992, chiang1995cpflow} does not natively resolve limit-induced bifurcations (LIBs)~\cite{yue2007lib} inside nested subnetworks or converter circles; and transmission--distribution co-simulation either flattens all buses into one system or iterates across first-order boundary equivalents~\cite{ward1949equivalent, monticelli1979ward, sun2015mss}.

Restoring steady-state power flow to the device and substructure scale addresses these issues within one formulation: a transformer, a generating station, a GFM converter, and an entire distribution city or Virtual Power Plant (VPP) all interact with passive busbars through finite terminals. Unlike EMT simulation—where a discrete time step $\Delta t$ decouples device internals from the network—steady-state power flow couples all internal device controls, inequality limits, and island-wide active-power sharing simultaneously in algebraic form. Maintaining sparse-solver efficiency therefore requires condensing internal device variables and complementarity multipliers locally while exporting their consistent terminal sensitivities to the network Jacobian.

Building upon Kron reduction~\cite{dorfler2013kron}, diakoptics~\cite{happ1970diakoptics}, sparse direct factorization~\cite{davis2010klu}, and augmented matrices~\cite{yeung2017amps}, this paper develops this device- and substructure-scale formulation~\cite{rustpower, cheng2026symbolic}; Fig.~\ref{fig:paper_roadmap} provides a visual roadmap linking the open challenges, unified core, four method pillars, and verified benchmarks across the manuscript. Section~\ref{sec:gfem} formulates the nodal duality, unified device hierarchy, and consistent-tangent GFM VSC model yielding effective constrained sharing weights $w_i^{\mathrm{eff}} = \partial P_i/\partial\rho$ and cross-couplings $\partial Q_i/\partial\rho$. Section~\ref{sec:condensation} presents dual-channel condensation, global-vs.-Kron equivalence, adjacent-face box-complementarity transitions, event-bordered nonsmooth continuation, recursive DC cold-start, and Frozen-Schur equivalents. Section~\ref{sec:cases} validates the framework across IEEE~39/118/300, 120- and 1{,}750-bus SimBench~2034~\cite{meinecke2020simbench}, a multi-regime pure-GFM VSC island, and 11 continental benchmarks up to the 70{,}000-bus ACTIVSg70k grid~\cite{birchfield2017synthetic}.

\section{Generalized Finite-Element Formulation: From KCL Junctions to Subnetworks}
\label{sec:gfem}

\begin{figure*}[!t]
  \centering
  \includegraphics[width=0.66\textwidth]{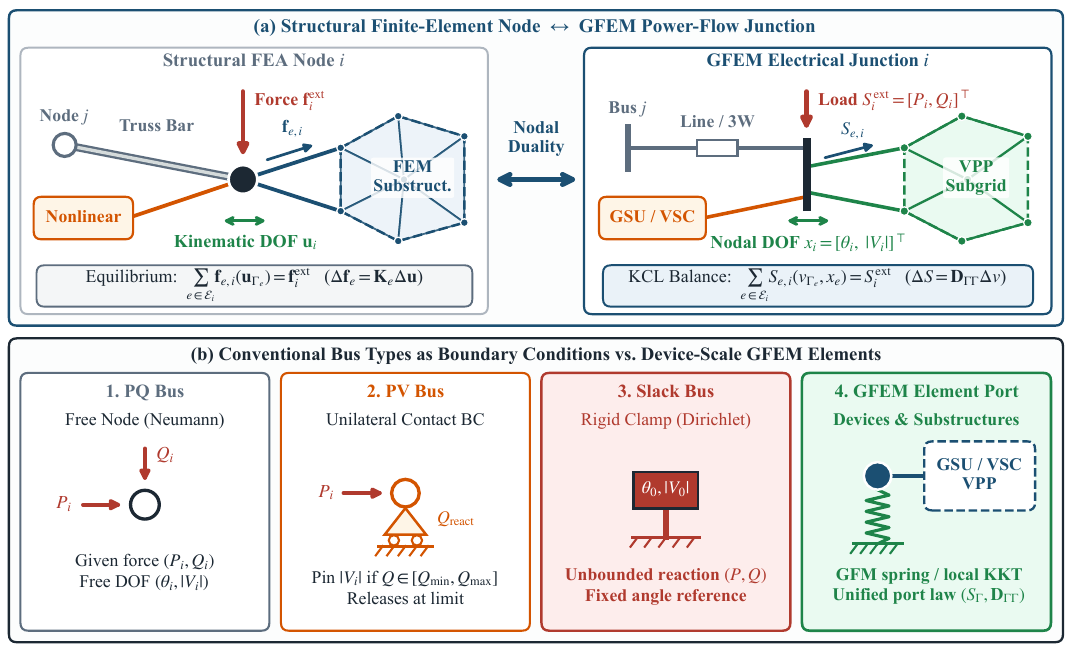}
  \caption{Structural finite-element duality for steady-state power flow: (a)~structural mesh node ($\bm{u}_i, \bm{f}_i^{\mathrm{ext}}$) vs.\ electrical KCL junction ($x_i=[\theta_i,|V_i|]^\top, S_i^{\mathrm{ext}}=[P_i,Q_i]^\top$); (b)~conventional PQ, PV, and Slack buses represented as nodal boundary conditions alongside device-scale GFEM ports.}
  \label{fig:legacy_vs_gfem}
\end{figure*}

In structural FEA~\cite{guyan1965reduction}, every mesh node $i$ carries uniform kinematic degrees of freedom (DOFs) $\bm{u}_i$ whose incident element restoring forces $\sum_e \bm{f}_{e,i}(\bm{u}_{\Gamma_e})$ balance external loads $\bm{f}_i^{\mathrm{ext}}$. Steady-state AC power flow admits the corresponding electrical formulation (Fig.~\ref{fig:legacy_vs_gfem}(a)): every bus $i\in\mathcal{N}$ is a passive Kirchhoff Current Law (KCL) junction carrying polar \emph{nodal voltage DOFs} $x_i = [\theta_i, |V_i|]^\top$ ($V_i = |V_i|e^{j\theta_i}$) balanced against external nodal loads $S_i^{\mathrm{ext}} = S_{i,\mathrm{sched}}$, while each incident element $e \in \mathcal{E}_i$ draws complex power $S_{e,i} = P_{e,i} + j Q_{e,i}$ under the leaving-bus convention.

\subsection{Pure KCL Junctions, Boundary Supports, and Terminal Law}
\label{sec:gfem_kcl}

Rather than classifying buses into static PQ, PV, and Slack types, GFEM-PF treats them as nodal boundary supports (Fig.~\ref{fig:legacy_vs_gfem}(b)): a free Neumann load, a unilateral voltage support whose reactive reaction $Q_{\mathrm{react},i}$ lifts off at $[Q_{\min,i}, Q_{\max,i}]$, and an idealized rigid Dirichlet clamp. Every junction $i \in \mathcal{N}$ satisfies the same KCL balance:
\begin{equation}
  F_i(\bm{x}, \bm{\chi}, \bm{\lambda})
  = \sum_{e \in \mathcal{E}_i} S_{e,i}(v_{\Gamma_e}, x_e, \lambda_e)
  - S_{i,\mathrm{sched}} = 0,
  \label{eq:kcl_junction}
\end{equation}
where $v_{\Gamma_e} \in \mathbb{R}^{2b_e}$ stacks polar voltages on terminal set $\Gamma_e \subseteq \mathcal{N}$ ($b_e = |\Gamma_e| \ge 1$), $\bm{\chi} = \{x_e\}$ holds encapsulated internal states, and $\bm{\lambda} = \{\lambda_e\}$ holds external scalar controls or continuation parameters.

Whether an asset is a transformer, a multi-unit power plant, or an entire city distribution grid, it enters \eqref{eq:kcl_junction} through one \emph{Parameterized GFEM Substructure} contract with internal balance $G_e(x_e; v_{\Gamma_e}, \lambda_e) = 0$ and terminal power map $S_{\Gamma_e} = h_e(x_e, v_{\Gamma_e}, \lambda_e)$. Linearizing and eliminating $\Delta x_e$ locally yields the universal \emph{GFEM Terminal Constitutive Law}:
\begin{equation}
  \Delta S_{\Gamma_e}
  = \Delta S_{\Gamma_e}^{(0)}
  + \bm{D}_{\Gamma\Gamma}^{(e)} \Delta v_{\Gamma_e}
  + \bm{U}_{\lambda}^{(e)} \Delta \lambda_e,
  \label{eq:gfem_constitutive}
\end{equation}
with autonomous mismatch $\Delta S_{\Gamma_e}^{(0)} = -(\partial h_e/\partial x_e)(\partial G_e/\partial x_e)^{-1} G_e$ and exact Schur sensitivities
\begin{equation}
  \begin{aligned}
    \bm{D}_{\Gamma\Gamma}^{(e)} &= \frac{\partial h_e}{\partial v_{\Gamma_e}} - \frac{\partial h_e}{\partial x_e}\!\left(\frac{\partial G_e}{\partial x_e}\right)^{-1}\!\frac{\partial G_e}{\partial v_{\Gamma_e}}, \\
    \bm{U}_{\lambda}^{(e)} &= \frac{\partial h_e}{\partial \lambda_e} - \frac{\partial h_e}{\partial x_e}\!\left(\frac{\partial G_e}{\partial x_e}\right)^{-1}\!\frac{\partial G_e}{\partial \lambda_e}.
  \end{aligned}
  \label{eq:gfem_schur}
\end{equation}
Once the surrounding grid solves $(\Delta v_{\Gamma_e}, \Delta\lambda_e)$, element $e$ recovers its exact internal Newton step locally via
\begin{equation}
  \Delta x_e = \Delta x_e^{(0)} + \bm{\Psi}_V^{(e)} \Delta v_{\Gamma_e} + \bm{\Psi}_\lambda^{(e)} \Delta \lambda_e,
  \label{eq:gfem_recovery}
\end{equation}
with $[\Delta x_e^{(0)}, \bm{\Psi}_V^{(e)}, \bm{\Psi}_\lambda^{(e)}] = -(\partial G_e/\partial x_e)^{-1}[G_e, \partial G_e/\partial v_{\Gamma_e}, \partial G_e/\partial \lambda_e]$.

Well-posedness under arbitrary device composition is verified before iteration~0 via a per-bus ownership check tracking voltage clamps, active and reactive actuators, fixed power injections, and island angle references, ensuring every clamp has a matching actuator, no conflicting clamps collide, and every energized island has at least one angle reference.

\subsection{Passive Apparatus: Generalized \texorpdfstring{$\pi$}{pi}-Branches and Three-Winding Transformers}
\label{sec:gfem_linear}

Linear passive elements stamp once into $\Ybus$ at compile time. A generalized two-port $\pi$-branch with series admittances $y_{ft}, y_{tf}$, shunts $y_{\mathrm{sh},1}, y_{\mathrm{sh},2}$, and complex ratios $a_1 = t_1 e^{j\phi_1}, a_2 = t_2$ handles series compensation ($x{<}0$) and phase shifts natively. A three-winding transformer is modeled as one 3-port element ($b_e = 3$) without a synthetic star bus: eliminating internal star KCL $(y_\star + \sum_{k\in\mathcal{W}} y_k)V_\star = \sum_{k\in\mathcal{W}} (y_k/a_k) V_k$ yields the exact $3\times 3$ terminal admittance matrix
\begin{equation}
  {[\bm{Y}_{3\mathrm{W}}]}_{pq}
  = \delta_{pq}\!\left(\frac{y_p}{|a_p|^2} + \delta_{p1} y_{m,1}\right)
  - \frac{y_p y_q}{y_\Sigma\, a_p^* a_q},
  \label{eq:trafo3w_y3}
\end{equation}
where $y_\Sigma = y_\star + \sum_{k\in\mathcal{W}} y_k$. If any winding $w \in \mathcal{W}$ has zero leakage impedance ($|z_w| \to 0$), the analytical limit pins $V_\star = V_w/a_w$, replacing the $w$-th diagonal by $(y_\star+\sum_{k\neq w}y_k)/|a_w|^2 + \delta_{w1}y_{m,1}$ and cross-couplings by $-y_k/(a_w^* a_k)$ without numerical singularity, and reconstructs $V_\star$ and winding flows post-convergence.

\subsection{Generating Stations as Single-Terminal Elements}
\label{sec:gfem_gen}

GFEM supports three compatible generator representations without bus-type tables:
\begin{enumerate}
  \item \emph{Nodal Supports \& Coordinated Controls}: composable bus angle/voltage clamps and cross-bus distributed slack or remote voltage control (RVC) driving $u_j(\rho) = \clip(u_{0,j} + w_j \rho, u_{\min,j}, u_{\max,j})$.
  \item \emph{Single-Unit GSU Plant} ($b_e{=}1, n_e{=}2$): encapsulates $x_e = [\theta_g, |V_g|]^\top$ behind step-up $\bm{Y}_{\mathrm{gsu}}$ ($\bm{J}_{gg}, \bm{J}_{gs}, \bm{J}_{sg}, \bm{J}_{ss}^{\mathrm{dir}}$, residual $f_g$). Closed-form elimination stamps $2\times 2$ diagonal block $\bm{D}_s = \bm{J}_{ss}^{\mathrm{dir}} - \bm{J}_{sg}\bm{J}_{gg}^{-1}\bm{J}_{gs}$ and $\Delta S_s^{(0)} = -\bm{J}_{sg}\bm{J}_{gg}^{-1}f_g$ in $Q$-limited mode, reducing to scalar pivot $j_{PP} = -\operatorname{Im}(V_g(y_{gs}V_s)^*)$ in PV mode.
  \item \emph{Multi-Unit Star Plant} ($b_e{=}1, n_e{=}2m, p_e{=}1$): $m$ parallel GSU units share $|V_s|=V_{\mathrm{set}}$ via $\lambda$ ($Q_{\mathrm{cmd},u}(\lambda)=\clip(Q_{0,u}+\alpha_u\lambda, Q_{\min,u}, Q_{\max,u})$), condensing locally and summing directly onto POI bus $s$ with zero added buses and $k \le 1$.
\end{enumerate}

\subsection{Grid-Forming Converters, Consistent Tangents, and Storage}
\label{sec:gfem_vsc}

\begin{figure*}[!t]
  \centering
  \includegraphics[width=0.76\textwidth]{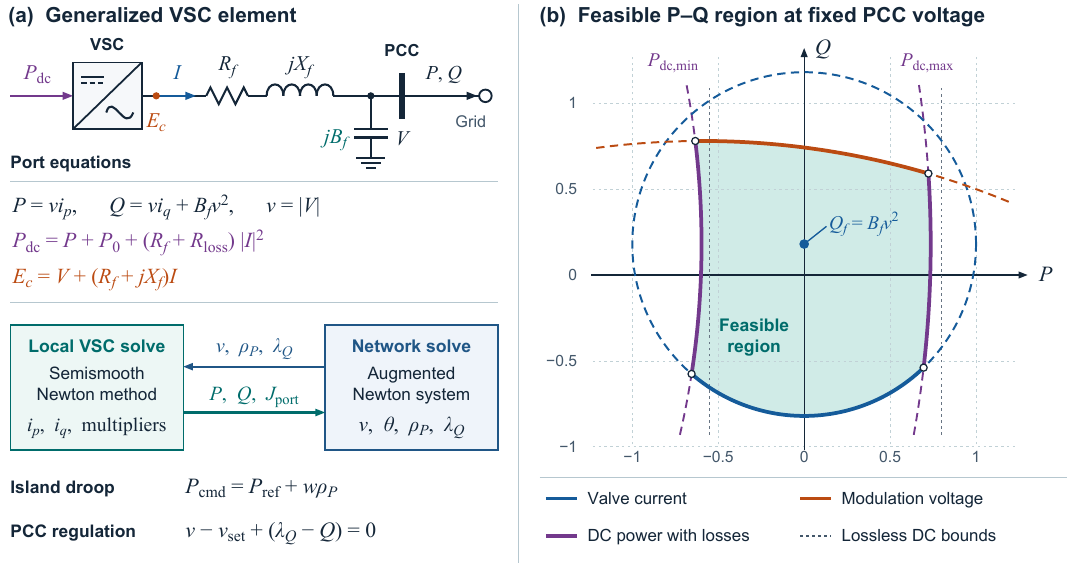}
  \caption{Generalized steady-state AC voltage-source converter (VSC) element. (a)~The local semismooth Newton solver eliminates branch current components $(i_p, i_q)$ and constraint multipliers $\bm{\mu}$, returning terminal injections $(P, Q)$ and their consistent tangent $\bm{J}_{\mathrm{port}}$ to the network solver; control equations illustrate grid-forming power sharing with local PCC voltage regulation. (b)~Admissible $P$--$Q$ region satisfying valve-current, modulation-voltage, and lossy DC-power bounds simultaneously (solid arcs: binding limits; dashed curves: extended boundaries; gray dotted lines: lossless DC bounds; blue dot: current-circle center at $Q_f = B_f v^2$, illustrated for $v{=}I_{\max}{=}1$, $R_f{=}0.035$, $X_f{=}0.24$, $B_f{=}0.18$, $R_{\mathrm{loss}}{=}0.055$, $P_0{=}0.015$, $E_{\max}{=}1.135$, and $[P_{\mathrm{dc},\min}, P_{\mathrm{dc},\max}]{=}[-0.55, 0.80]$\,p.u.).}
  \label{fig:vsc_generalized}
\end{figure*}

Conventional AC power-flow implementations (e.g., pandapower~\cite{thurner2018pandapower}) typically model a VSC through predefined terminal control modes (fixed voltage, fixed reactive power, or AC slack) coupled to auxiliary internal nodes whose residual equations are substituted per mode (Table~\ref{tab:vsc_ac_compare}). Under device-scale GFEM modeling, a VSC ($b_e{=}1$) connected to PCC bus $i$ with voltage $V_i = v_i e^{j\theta_i}$ is instead encapsulated as a single nonlinear 1-port substructure (Fig.~\ref{fig:vsc_generalized}(a)). Writing the converter branch current in PCC-aligned coordinates as $I_i = (i_{pi} - j i_{qi}) e^{j\theta_i}$ behind series filter impedance $Z_{fi} = R_{fi} + j X_{fi}$ and shunt susceptance $B_{fi}$, the AC terminal injections, internal bridge voltage $E_{ci}$, and DC-side power $P_i^{\mathrm{dc}}$ are
\begin{equation}
  \begin{aligned}
    P_i &= v_i i_{pi}, \qquad Q_i = v_i i_{qi} + B_{fi} v_i^2, \\
    E_{ci} &= V_i + (R_{fi} + j X_{fi}) I_i, \\
    P_i^{\mathrm{dc}} &= P_i + P_{0,i} + (R_{fi} + R_{\mathrm{loss},i})(i_{pi}^2 + i_{qi}^2).
  \end{aligned}
  \label{eq:vsc_ac_dc}
\end{equation}

The converter pairs orthogonal active and reactive control laws across all synchronous and inverter-based resources. On the active channel, island frequency droop couples converter output to the same island-wide distributed-balancing scalar $\rho$ used by synchronous governors,
\begin{equation}
  P_i^{\mathrm{cmd}} = P_i^{\mathrm{ref}} + w_i \rho,
  \label{eq:vsc_freq_droop}
\end{equation}
where setting $w_i = 0$ recovers fixed-power operation with zero matrix rebuilds; alternatively, local angle-spring droop enforces
\begin{equation}
  g_P^{\mathrm{GFM}}(E_{ci}, V_i) \equiv \delta_{ci} - \delta_{\mathrm{ref}} + k_p\big(P_i - P_i^{\mathrm{ref}}\big) = 0.
  \label{eq:vsc_gfm_droop}
\end{equation}
On the reactive channel, fixed $Q$, IEEE~1547 Volt-VAR droop, internal EMF droop, or exact PCC voltage regulation can be selected. For PCC voltage control, introducing a scalar reactive command $\lambda_{Qi}$ yields the single boundary residual
\begin{equation}
  \Phi_i^V = v_i - v_i^{\mathrm{set}} + (\lambda_{Qi} - Q_i) = 0.
  \label{eq:vsc_pcc_phi}
\end{equation}
Inside the feasible region, local stationarity enforces $Q_i = \lambda_{Qi}$ so \eqref{eq:vsc_pcc_phi} pins $v_i = v_i^{\mathrm{set}}$; when a hardware limit binds, $\lambda_{Qi} - Q_i$ absorbs the reactive shortfall without changing equation structure, and releases back to voltage regulation automatically once $v_i$ recovers.

Physical limits define the coupled $P$--$Q$ feasible region in Fig.~\ref{fig:vsc_generalized}(b):
\begin{equation}
  \begin{aligned}
    i_{pi}^2 + i_{qi}^2 &\le I_{\max,i}^2, \qquad |E_{ci}|^2 \le E_{\max,i}^2, \\
    P_{\min,i}^{\mathrm{dc}} &\le P_i^{\mathrm{dc}} \le P_{\max,i}^{\mathrm{dc}},
  \end{aligned}
  \label{eq:vsc_limits}
\end{equation}
with weighted active/reactive priority (active-priority, reactive-priority, or angle-preserving). Collecting the internal device states $z_i = (i_{pi}, i_{qi}, \bm{\mu}_i)$ (currents and local KKT multipliers) and external coordination coordinates $x_i = (\theta_i, v_i, \lambda_{Qi}, \rho)$, the local semismooth KKT system $F_i(z_i, x_i) = 0$ is solved in a stack-allocated dense kernel ($\dim \le 5$). Implicit differentiation and static condensation—an instance of \eqref{eq:gfem_schur}—produce the consistent terminal tangent
\begin{equation}
  \bm{K}_i = \frac{\partial S_i}{\partial x_i} - \frac{\partial S_i}{\partial z_i}\!\left(\frac{\partial F_i}{\partial z_i}\right)^{-1}\!\frac{\partial F_i}{\partial x_i},
  \label{eq:vsc_consistent_tangent}
\end{equation}
using the corresponding generalized Jacobian at nonsmooth limit transitions. Crucially, the $\rho$-column of \eqref{eq:vsc_consistent_tangent} supplies both the \emph{effective incremental participation factor} and the \emph{active--reactive limit cross-coupling} directly to the global Newton system:
\begin{equation}
  w_i^{\mathrm{eff}} = \frac{\partial P_i}{\partial \rho}, \qquad \frac{\partial Q_i}{\partial \rho}.
  \label{eq:vsc_weff}
\end{equation}
Unlike preset constant participation factors, $w_i^{\mathrm{eff}}$ reflects each converter's physical headroom at the current operating point: $w_i^{\mathrm{eff}} = w_i$ in the interior, drops to $0$ when $P_i^{\mathrm{dc}}$ saturates, and decreases continuously along the valve-current or modulation-voltage circle while $\partial Q_i/\partial\rho \neq 0$ informs the host Jacobian how active-power redistribution alters reactive voltage support.

\begin{table}[!t]
\centering
\scriptsize
\caption{AC-Side VSC Modeling: Node/Mode-Based vs.\ Device-Scale GFEM}
\label{tab:vsc_ac_compare}
\renewcommand{\arraystretch}{1.10}
\setlength{\tabcolsep}{1.8pt}
\begin{tabular}{@{}lll@{}}
\toprule
\textbf{AC Aspect} & \textbf{Node/Mode (e.g., pandapower)} & \textbf{Device-Scale GFEM} \\
\midrule
Interface & PCC + auxiliary buses & Single 1-port element \\
Control law & Predefined AC modes & Laws + complementarity \\
$P$ sharing & Fixed $P$ or AC Slack & Shared $\rho$ ($P^{\mathrm{ref}}{+}w\rho$) \\
Sharing gain & Preset constant weight & Tangent $w_i^{\mathrm{eff}}{=}\partial P_i/\partial\rho$ \\
$V$-limit release & External mode switch & Unified $\Phi_i^V$ auto-release \\
$I_{\max},E_{\max},P_{\mathrm{dc}}$ & External check / clip & Local KKT + priority \\
$P$--$Q$ coupling & Outer-loop updates & Exact $\partial Q_i/\partial\rho$ in $\bm{K}_i$ \\
\bottomrule
\end{tabular}
\end{table}

\begin{remark}[Decoupled $d$-Axis Actuation of Lossy DC Power Bounds]
\label{rem:vsc_d_axis}
Because $P_i^{\mathrm{dc}}(i_{pi}, i_{qi}) = v_i i_{pi} + r_{\mathrm{tot},i}(i_{pi}^2 + i_{qi}^2) + P_{0,i}$ is quadratic in $(i_{pi}, i_{qi})$, its lower-bound superlevel set $P_i^{\mathrm{dc}} \ge P_{\min,i}^{\mathrm{dc}}$ is non-convex in the 2D current plane (Fig.~\ref{fig:vsc_generalized}(b)). Coupling the DC multiplier $\mu_{d,i}$ symmetrically into the $q$-axis stationarity equation via $\mu_{d,i}\,\partial P_i^{\mathrm{dc}}/\partial i_{qi}$ would allow negative multipliers ($\mu_{d,i}<0$) to amplify $|i_{qi}|$ to dissipate AC surplus in $r_{\mathrm{tot},i}$, inverting the PCC regulation slope ($1-\partial Q_i/\partial\lambda_{Qi}<0$) and introducing an artificial Hessian singularity as $1 + (2 r_{\mathrm{tot},i}/v_i)\mu_{d,i}\to 0$. Consistent with physical $dq$-decoupled converter control, the DC bound acts solely on the $d$-axis equation ($f_{0,i} + \mu_{d,i} = 0$) while retaining the exact lossy balance in the constraint row. For fixed $i_{qi}$ on the normal operating branch $v_i + 2 r_{\mathrm{tot},i} i_{pi} > 0$, this reduces the DC bound to a 1D interval constraint on $i_{pi}$ and eliminates the $\mu_{d,i}$-induced singularity ($\det \bm{A} = -(v_i + 2 r_{\mathrm{tot},i} i_{pi})$ when only $P_i^{\mathrm{dc}}$ binds); the resistive transfer vertex $v_i + 2 r_{\mathrm{tot},i} i_{pi} = 0$ and tangential corners with simultaneous $I_{\max}$ or $E_{\max}$ contact remain separate geometric boundaries.
\end{remark}

\begin{remark}[Physical Angle Springs Replacing Rigid Slacks]
\label{rem:slackless_droop}
A fixed Slack bus clamps $\theta_0{=}0$ with unbounded active reaction. Under \eqref{eq:vsc_gfm_droop}, an angle-droop GFM source retains both $\delta_{ci}$ and $\theta_i$, acting as an elastic angular spring ($dP_i/d\theta_i \approx -(X_{fi}+k_p)^{-1}$) that exposes torque angle $\Delta\delta = \delta_{ci} - \theta_i$ and synchronizing stiffness $K_S = (|E_{ci}|v_i/X_{fi})\cos(\Delta\delta)$. Zero-Slack grids remain nonsingular, share mismatches across multiple GFM units, survive islanding without bus reclassification, identify pull-out ($K_S \to 0$), and recover fixed-angle Slack continuously as $(X_{fi},k_p)\to(0,0)$.
\end{remark}

A battery energy storage element ($b_e{=}1, n_e{=}0$) or a DC-envelope VSC bounds step-$t$ active power by both converter ratings and SoC headroom, $P_{\min,t} = \max(-P_{\mathrm{dis}}^{\max}, -\tfrac{\eta_d E_{\max}}{\Delta t}(\mathrm{SoC}_t-\mathrm{SoC}_{\min}))$ and $P_{\max,t} = \min(P_{\mathrm{chg}}^{\max}, \tfrac{E_{\max}}{\eta_c\Delta t}(\mathrm{SoC}_{\max}-\mathrm{SoC}_t))$, enforcing IEEE~1547 droops and apparent-power or valve-current envelopes under selectable active/reactive priority.

\subsection{Recursive Subnetworks: An Entire City as One Element}
\label{sec:gfem_subdomain}

In GFEM-PF, a subnetwork is a multi-port substructure whose interior $x_k$ is itself a GFEM network coupled to its parent via $b_k \ge 1$ AC ties ($r \in \{1,\dots,b_k\}$, live switch $\sigma_r \in \{0,1\}$, kept outside the child's static $\bm{Y}_I^{(k)}$) plus scalar channels $\lambda_k \in \mathbb{R}^{p_k}$. Factoring the child Jacobian $\mathcal{A}_k$ \emph{once} per outer iteration solves the multi-RHS system
\begin{equation}
  \mathcal{A}_k
  \begin{bmatrix} \Delta x_k^{(0)} & \bm{\Psi}_V^{(k)} & \bm{\Psi}_\lambda^{(k)} \end{bmatrix}
  = \begin{bmatrix} -\bm{R}_k & -\bm{\mathcal{B}}_k & -\bm{\mathcal{G}}_k \end{bmatrix},
  \label{eq:subdomain_multi_rhs}
\end{equation}
and projects onto parent-side tie powers $S_{p_r}(v_{p_r}, v_{c_r})$ as
\begin{equation}
  \begin{aligned}
    {[\bm{D}_{\Gamma\Gamma}^{(k)}]}_{rq} &= \delta_{rq}\,\bm{J}_{ss,r}^{\mathrm{dir}} + \bm{J}_{sg,r}\,\bm{\Psi}_{V,[c_r,q]}^{(k)}, \\
    {[\bm{U}_\lambda^{(k)}]}_{rj} &= \bm{J}_{sg,r}\,\bm{\Psi}_{\lambda,[c_r,j]}^{(k)},
  \end{aligned}
  \label{eq:subdomain_schur}
\end{equation}
reproducing \eqref{eq:gfem_constitutive} verbatim for arbitrary $D$-level nesting and zero-rebuild live tie switching ($\sigma_r \in \{0,1\}$).

\section{Dual-Channel Condensation, Algebraic Equivalence, and Localized Solving}
\label{sec:condensation}

Once devices and distribution subnetworks share the terminal interface \eqref{eq:gfem_constitutive}, four computational questions arise: preserving matrix sparsity under switching and limit changes, guaranteeing exact equivalence across collapsed subgrids and nonsmooth continuation, initializing phase-shifted hierarchies from flat starts, and isolating local edits via Frozen-Schur equivalents.

\subsection{Channel~A, Channel~B, and Parallel-Tie Collapse}
\label{sec:cond_channels}

\begin{figure*}[!t]
  \centering
  \includegraphics[width=0.65\textwidth]{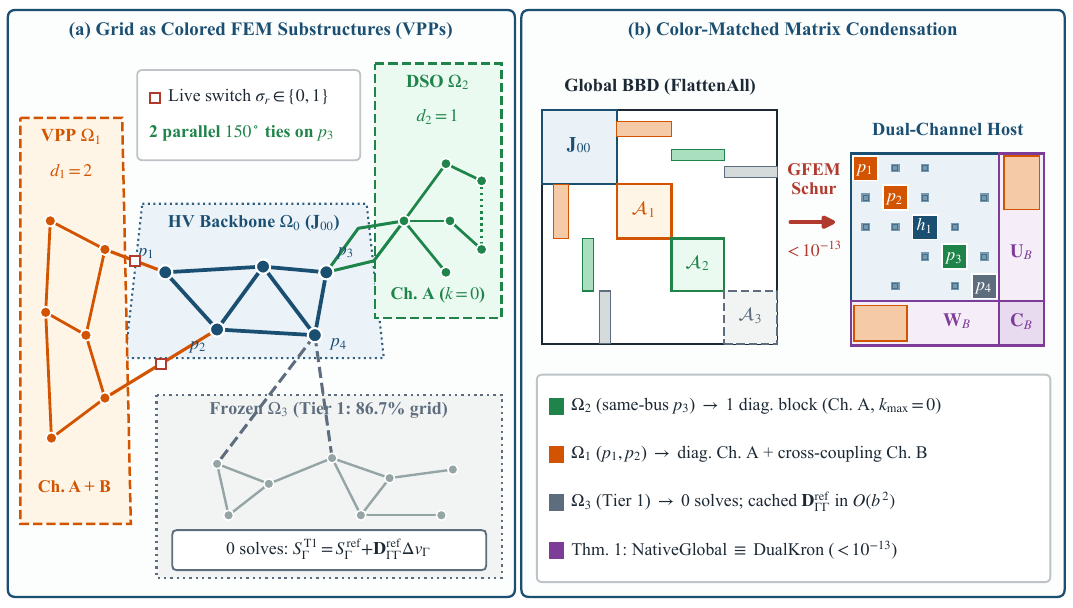}
  \caption{Substructure partitioning and color-matched matrix condensation: (a)~multi-port VPP $\Omega_1$ (orange), dual-transformer subgrid $\Omega_2$ (green, parallel ties on HV bus $p_3$), and frozen Tier~1 subgrids $\Omega_3$ (gray); (b)~exact BBD-to-host mapping showing Proposition~\ref{prop:parallel_tie} collapse ($\Omega_2 \to 2{\times}2$ diagonal block, $k_{\max}{=}0$), Channel-B borders ($\Omega_1$), and zero-solve Tier~1 stamping ($\Omega_3$).}
  \label{fig:dual_channel_arch}
\end{figure*}

At any hierarchy level, a host network couples its fixed-pattern passive admittance Jacobian $\bm{J}_{00}(\bm{x}_0) \in \mathbb{R}^{n_0\times n_0}$ to incident GFEM elements through two separated channels (Fig.~\ref{fig:dual_channel_arch}):
\begin{equation}
  \begin{bmatrix}
    \bm{J}_{00} + \bm{D}_A & \bm{U}_B \\
    \bm{W}_B & \bm{C}_B
  \end{bmatrix}
  \begin{bmatrix}
    \Delta \bm{x}_0 \\
    \Delta \bm{\mu}_B
  \end{bmatrix}
  = -
  \begin{bmatrix}
    \bm{R}_0 + \bm{r}_A \\
    \bm{R}_B
  \end{bmatrix}.
  \label{eq:host_bordered}
\end{equation}
\emph{Channel~A (diagonal port accumulation, $k{=}0$)} adds every 1-port device (single-unit GSU plants, storage, GFL/GFM converters, and single-bus subgrids) directly into existing $2\times 2$ diagonal blocks of $\bm{J}_{00}$ ($[\bm{D}_A]_{ii} \mathrel{+}= \bm{D}_{ii}^{(e)}$, $[\bm{r}_A]_i \mathrel{+}= S_i^{(e)} + \Delta S_i^{(0),(e)}$). Because $\bm{J}_{00}$ already allocates $2\times 2$ diagonal entries for every active bus, Channel~A introduces zero structural fill-in and preserves symbolic LU factors across $Q$-limit, valve-current, and SoC regime transitions.

\emph{Channel~B (on-demand border augmentation, dimension $k$)} isolates scalar coordination variables (multi-unit star-plant $\lambda$, RVC/distributed-slack $\rho$, zero-droop VSC voltage regulation, CPF loading $\alpha$) together with the off-diagonal cross-port coupling $\bm{D}_{\mathrm{off}}^{(k)}$ of multi-bus subnetworks ($d_k = |\Gamma_k^{\mathrm{uniq}}| \ge 2$) via auxiliary port variables $\bm{z}_k = \Delta v_{\Gamma_k^{\mathrm{uniq}}}$ ($\bm{U}_B \leftarrow \bm{D}_{\mathrm{off}}^{(k)}, \bm{W}_B \leftarrow \bm{E}_{\Gamma_k}, \bm{C}_B \leftarrow -\bm{I}_{2d_k}$), keeping the host core $\bm{J}_{\mathrm{host}} = \bm{J}_{00} + \bm{D}_A$ strictly sparse.

In practical TSO--DSO grids, urban substations frequently connect an MV distribution network to a single HV busbar through two or three parallel step-down transformers for $N{-}1$ redundancy. Rather than inflating Channel~B, parallel substation transformers collapse completely into Channel~A:

\begin{proposition}[Same-Parent-Bus Parallel-Tie Collapse]
\label{prop:parallel_tie}
If subnetwork $k$ connects through $b_k \ge 2$ parallel ties terminating on the \emph{same} parent bus $p$ ($d_k = 1$), all $b_k^2$ blocks of \eqref{eq:subdomain_schur} sum onto bus $p$'s existing $2\times 2$ Channel-A diagonal block, $\bm{D}_{pp}^{(k)} = \sum_{r,q=1}^{b_k} {[\bm{D}_{\Gamma\Gamma}^{(k)}]}_{rq}$ and $\Delta S_p^{(0),(k)} = \sum_{r=1}^{b_k} \Delta S_{p,r}^{(0),(k)}$, yielding $k = 0$ and zero fill-in because every tie shares $\Delta v_{p_q} = \Delta v_p$.
\end{proposition}

\subsection{Global Assembly vs.\ Dual-Kron: Equivalence, Trade-Offs, and CPF}
\label{sec:cond_tradeoff}

Because element evaluation is decoupled from linear-system assembly, \eqref{eq:host_bordered} can be solved by two interchangeable backends without altering any element model:
\begin{enumerate}
  \item \emph{Fixed-Sparsity Global Assembly}: assembles \eqref{eq:host_bordered} into one CSC matrix reserving all potential border rows and columns at compile time; inactive border slots are parked numerically ($C_{jj} = 1$, zero off-diagonals and RHS) so symbolic LU analysis runs only once.
  \item \emph{Dual-Kron / On-Demand Schur}: factors $\bm{J}_{\mathrm{host}}$ once and solves only currently active borders of size $k$ via
  \begin{equation}
    \begin{aligned}
      \bm{S}_B &= \bm{C}_B - \bm{W}_B \bm{J}_{\mathrm{host}}^{-1} \bm{U}_B, \\
      \bm{S}_B \Delta \bm{\mu}_B &= -\bm{R}_B + \bm{W}_B \bm{J}_{\mathrm{host}}^{-1} (\bm{R}_0 + \bm{r}_A), \\
      \Delta \bm{x}_0 &= -\bm{J}_{\mathrm{host}}^{-1} \big(\bm{R}_0 + \bm{r}_A + \bm{U}_B \Delta \bm{\mu}_B\big),
    \end{aligned}
    \label{eq:border_schur}
  \end{equation}
  skipping border operations entirely whenever $k = 0$.
\end{enumerate}

\begin{theorem}[Exact Algebraic Equivalence]
\label{thm:equivalence}
Starting from identical initial states using the same active limit states and damping step $\eta$ at each iteration, whenever $\bm{J}_{\mathrm{host}}$, active child Jacobians $\mathcal{A}_k$, and the condensed border Schur complement $\bm{S}_B$ (equivalently, the full augmented system) are nonsingular, global assembly, Dual-Kron condensation, and an uncondensed flat network generate algebraically identical Newton iterates at every step, since \eqref{eq:gfem_schur}--\eqref{eq:gfem_recovery} and \eqref{eq:border_schur} perform exact block Gaussian elimination on the full KKT Jacobian.
\end{theorem}

\begin{table}[!t]
\centering
\footnotesize
\caption{Engineering Trade-Offs: Flat Global Solve vs.\ Dual-Kron Substructuring}
\label{tab:global_vs_kron}
\renewcommand{\arraystretch}{1.12}
\setlength{\tabcolsep}{2.6pt}
\begin{tabular}{@{}lcc@{}}
\toprule
\textbf{Operating Scenario} & \textbf{Flat Global} & \textbf{Dual-Kron} \\
\midrule
Single full-grid solve & \textbf{Faster} (1 LU) & Multi-world dispatch \\
Wide mesh cut ($d_k\!\gg\!10$) & \textbf{Faster} (sparse) & Dense $2d_k{\times}2d_k$ Schur \\
Parallel-tie TSO--DSO & Standard fill & \textbf{Zero fill ($k_{\max}{=}0$)} \\
Live $N{-}1/N{-}2$ \& islanding & Rebuild / singular & \textbf{Zero-rebuild, exact} \\
Multi-owner TSO--DSO & Exposes interior & \textbf{Terminal-only law} \\
Localized edit (Tier~1) & Re-solves 100\% & \textbf{4.66$\times$--5.07$\times$ faster} \\
\bottomrule
\end{tabular}
\end{table}

Theorem~\ref{thm:equivalence} guarantees that expanding or collapsing a city in Fig.~\ref{fig:scale_element} never alters the power-flow solution. Table~\ref{tab:global_vs_kron} summarizes the practical trade-off: on one solve of a static network, flat sparse LU is faster because it avoids multi-world dispatch and dense Schur blocks across wide cuts. Substructuring wins instead in interactive and multi-utility workflows—preserving zero-rebuild sparsity under live switching and islanding, keeping DSO interiors private behind \eqref{eq:gfem_constitutive}, and accelerating local edits via Tier~1 freezing.

\begin{remark}[Adjacent-Face Box-MCP Transition on Heterogeneous Grids]
\label{rem:box_mcp}
In large transmission networks with both stiff hubs and high-admittance degree-1 generator step-up (GSU) buses, the diagonal susceptance $|B_{ii}|$ can exceed the true reactive Schur sensitivity $S_{\mathrm{true},i} = \partial Q_i/\partial |V_i|$ by two orders of magnitude. Using a single global gain $\gamma_i = \alpha |B_{ii}|$ in the box-complementarity test $\midop(Q_i - Q_{\max,i},\, \gamma_i(|V_i| - V_{\mathrm{set},i}),\, Q_i - Q_{\min,i}) = 0$ can yield an empty stabilizing window for $\alpha$: large $\alpha$ induces direct $Q_{\min}\!\leftrightarrow\! Q_{\max}$ leaps on weak GSU leaves, whereas small $\alpha$ induces $Q_{\min}/\!Q_{\max}\!\leftrightarrow\!\mathrm{PV}$ oscillations on stiff hubs. Setting natural susceptance scaling $\gamma_i = \max(|B_{ii}|, 1)$ (which satisfies $|B_{ii}| \ge S_{\mathrm{true},i}$ by Schur monotonicity) together with an \emph{adjacent-face transition rule}—forbidding single-step $Q_{\min}\!\leftrightarrow\!Q_{\max}$ jumps when $Q_{\max,i} > Q_{\min,i}$ so opposite-bound reversals route through the regulating interior face first—eliminates both two-cycles without network-specific parameter tuning, while preserving exact KKT optimality at convergence.
\end{remark}

\subsection{Nonsmooth Event-Bordered Continuation Across Recursive Subnetworks}
\label{sec:cond_cpf}

Tracing PV curves past voltage-stability limits via continuation power flow (CPF)~\cite{ajjarapu1992, chiang1995cpflow} exposes three distinct critical phenomena: (i)~a smooth \emph{saddle-node bifurcation} (SNB), where the bulk Jacobian $\bm{J}_0$ remains well-conditioned while the small control Schur complement $\bm{S}_B$ becomes singular ($\sigma_{\min}(\bm{S}_B)\to 0$); (ii)~a sharp \emph{limit-induced bifurcation} (LIB)~\cite{yue2007lib}, where a device hitting its limit (e.g., PV$\to$PQ reactive saturation or a VSC current circle) reverses the PV curve immediately even though both pre- and post-limit Jacobians stay nonsingular; and (iii)~an \emph{active-power ceiling}, where fixed-frequency distributed-slack generation exhausts all headroom so no descending branch exists. Legacy outer-loop CPF relies on heuristic reactive-margin scans and forced PV/PQ rewrites that fail when limits reside inside nested subnetworks, converters, or simultaneous multi-device corners.

GFEM-PF resolves all three within the same device-agnostic port interface. Every continuous device limit is expressed by a signed \emph{limit-margin function} $h(\bm{x}_0, \bm{u}, \lambda)$ that is negative on the incoming branch and vanishes at switching:
\begin{itemize}
  \item \emph{Local PV $\leftrightarrow$ PQ}: $h_Q = (Q_g - Q_{\max}) - \gamma(|V_g| - V_{\mathrm{set}})$ tracks reactive margin while regulating and automatically triggers release back to PV once $|V_g|$ recovers to $V_{\mathrm{set}}$;
  \item \emph{VSC \& Storage capability circles}: using local KKT multipliers $\mu_I \ge 0$, valve-current ($g_I = \tfrac{1}{2}(I_p^2 + I_q^2 - I_{\max}^2) \le 0$), modulation ($g_E = \tfrac{1}{2}(|E_c|^2 - E_{\max}^2) \le 0$), and implicit storage ($g_S = \tfrac{1}{2}(P^2 + Q^2 - S_{\max}^2) \le 0$) circles publish $h_I = \mu_I + \gamma g_I = 0$ without square-root derivative blow-up as $P \to S_{\max}$;
  \item \emph{RVC \& Active-Power Ceiling}: group saturation $h_m = (\xi_m - \xi_m^+) - \gamma_m(|V_r|-V_{\mathrm{set}})$ and distributed-slack headroom $h_P = \rho - \rho_{\max}$.
\end{itemize}

\subsubsection{In-Place Event-Bordered Schur Localization}
Standard CPF augments \eqref{eq:host_bordered} with one loading column $-\bm{b}_{\mathrm{load}}$ and one pseudo-arclength row $g_{\mathrm{arc}}=0$. To locate an exact switching corner without modifying $\bm{J}_0$'s sparsity pattern (zero symbolic rebuilds), we simply replace $g_{\mathrm{arc}}=0$ in-place with $h(\bm{x}_0,\bm{u},\lambda)=0$ and eliminate $\bm{J}_0$:
\begin{equation}
  \bm{S}_{\mathrm{evt}} =
  \begin{bmatrix}
    \bm{S}_B & \bm{c}_\lambda + \bm{W}_B \bm{J}_0^{-1}\bm{b}_{\mathrm{load}} \\
    \bm{H}_u - \bm{H}_x \bm{J}_0^{-1}\bm{U}_B & H_\lambda + \bm{H}_x \bm{J}_0^{-1}\bm{b}_{\mathrm{load}}
  \end{bmatrix},
  \label{eq:s_evt}
\end{equation}
converging quadratically to the exact corner whenever the curve crosses $h=0$ transversely.

\subsubsection{PV Slope Ratio \texorpdfstring{$\mu$}{mu} and Multi-Device Margin Coordinate}
At an isolated single-device corner, switching adds a rank-1 update $\bm{S}_{\mathrm{post}} = \bm{S}_{\mathrm{pre}} + \bm{E}\bm{R}$ (where $\bm{E}$ is the post-limit power perturbation column and $\bm{R}$ is the network sensitivity back onto $h$). Reusing the already-factored $\bm{S}_{\mathrm{pre}}$—with \emph{zero} extra $\bm{J}_0$ factorization—yields the exact PV-curve slope ratio across the corner:
\begin{equation}
  \mu = 1 + \bm{R}\bm{S}_{\mathrm{pre}}^{-1}\bm{E}
      = \frac{\det\bm{S}_{\mathrm{post}}}{\det\bm{S}_{\mathrm{pre}}}
      = \frac{d\lambda^+/dh}{d\lambda^-/dh}.
  \label{eq:mu_ratio}
\end{equation}
Thus $\mu > 0$ certifies a regular limit bend (loading continues), whereas $\mu < 0$ is necessary and sufficient for a sharp LIB turnback, giving the exact post-limit descending tangent in one rank-1 Sherman--Morrison update ($\Delta\lambda^+/\Delta\lambda^- = \mu$).

When $r \ge 2$ devices hit limits simultaneously (including coupled clamping and release), parameterizing by $\Delta\lambda = 1$ fails whenever the curve folds back ($\Delta\lambda < 0$). Switching instead to a monotone positive margin coordinate $s = \bm{a}^\top \bm{h}$ ($\bm{a}^\top \bm{\delta} = 1$, where $\bm{\delta}$ is the incoming margin rate) induces a rank-1 shift on the $r\times r$ inter-device sensitivity matrix $\bm{M}^{(\lambda)} = \bm{I} + \bm{L} + \bm{R}\bm{S}_{\mathrm{pre}}^{-1}\bm{E}$:
\begin{equation}
  \bm{M}^{(a)} = \bm{M}^{(\lambda)} - \bm{\delta}\bm{a}^\top\!\big(\bm{M}^{(\lambda)} - \bm{I}\big), \quad
  \frac{d\lambda^+}{ds} = \frac{\det\bm{M}_{\mathcal{A}\mathcal{A}}^{(\lambda)}}{\det\bm{M}_{\mathcal{A}\mathcal{A}}^{(a)}}.
  \label{eq:multi_lcp}
\end{equation}
Solving the small $r\times r$ complementarity problem $0 \le \bm{\eta} \perp \bm{M}^{(a)}\bm{\eta} - \bm{\delta} \ge 0$ determines in one solve the exact switching subset $\mathcal{A} = \{j : \eta_j > 0\}$ (leaving $\eta_j = 0$ on its incoming branch), while $\det\bm{M}_{\mathcal{A}\mathcal{A}}^{(\lambda)}/\det\bm{M}_{\mathcal{A}\mathcal{A}}^{(a)} < 0$ certifies a multi-device LIB fold.

\subsubsection{Recursive Subnetwork Event Penetration}
To detect LIBs buried inside a $D$-level nested city or VPP without flattening, we append on-demand event perturbation columns $\bm{\mathcal{E}}_k$ to \eqref{eq:subdomain_multi_rhs} (zero extra columns on smooth steps) and condense the child's event sensitivities alongside \eqref{eq:subdomain_schur}:
\begin{equation}
  \begin{aligned}
    \bm{H}_p^{\mathrm{eff}} &= \bm{H}_p - \bm{H}_c \mathcal{A}_c^{-1}\bm{\mathcal{B}}_c, \qquad
    \bm{\mathcal{E}}_p^{\mathrm{eff}} = \bm{\mathcal{E}}_p - \bm{\mathcal{C}}_c \mathcal{A}_c^{-1}\bm{\mathcal{E}}_c, \\
    \bm{L}^{\mathrm{eff}} &= \bm{L} + \bm{H}_c \mathcal{A}_c^{-1}\bm{\mathcal{E}}_c.
  \end{aligned}
  \label{eq:recursive_leff}
\end{equation}
Physically, $\bm{L}^{\mathrm{eff}}$ captures the \emph{internal distribution-grid self-feedback}—how a local limit switch changes voltages across internal feeders before reaching the transmission tie.

\begin{theorem}[Exact Recursive Nonsmooth Equivalence]
\label{thm:recursive_lib}
When every eliminated child Jacobian $\mathcal{A}_c$ is nonsingular and \eqref{eq:recursive_leff} propagates bottom-up across all $D$ levels, the condensed event location $\lambda^\star$, multi-device matrix $\bm{M}_{\mathrm{recursive}}^{(a)}$, active support $\mathcal{A}$, and LIB slope ratio match the flattened network identically ($\bm{M}_{\mathrm{recursive}}^{(a)} = \bm{M}_{\mathrm{flat}}^{(a)}$), since eliminating $\Delta x_c = -\mathcal{A}_c^{-1}(\bm{\mathcal{B}}_c\Delta x_p + \bm{\mathcal{G}}_c\Delta\lambda + \bm{\mathcal{E}}_c\bm{\eta})$ preserves $\bm{L} + \bm{H}\bm{K}^{-1}\bm{G} = \bm{L}^{\mathrm{eff}} + \bm{H}_p^{\mathrm{eff}}\bar{\bm{K}}^{-1}\bm{\mathcal{E}}_p^{\mathrm{eff}}$ at every level.
\end{theorem}

\subsubsection{Active-Power Exhaustion, OLTC Remark, and Fast-Bounce Mode}
When all distributed-slack units saturate ($\partial P_i/\partial\rho \equiv 0$), the regulation column vanishes and \eqref{eq:s_evt} with $h_P = \rho - \rho_{\max} = 0$ stops cleanly at the physical active-power ceiling rather than misdiagnosing nearby reactive limits as a LIB.

\begin{remark}[Discrete Apparatus Extension (OLTC)]
\label{rem:oltc}
Continuous-tap on-load tap changers (OLTCs) with voltage deadband $[V_{\mathrm{set}}\pm\Delta V/2]$ fit directly as two-sided deadband Box-MCP ports inside \eqref{eq:s_evt}--\eqref{eq:multi_lcp}. Practical discrete tap steps are handled by truncating/quantizing the continuous tap upon crossing each half-step threshold $\pm\Delta t/2$ and running a free semismooth Newton polish with fixed tap ratio—preserving $\bm{Y}_{\mathrm{host}}$ sparsity with zero symbolic rebuilds.
\end{remark}

Finally, to avoid paying event-localization overhead on dozens of benign limit crossings, GFEM-PF defaults to a \emph{fast-bounce} continuation mode: regular steps disable sparse event assembly and execute a single free Box-MCP Newton corrector (absorbing benign PV, RVC, and VSC switches in batches), smooth SNBs use a zero-bisection Hermite nose estimate, and spectral SVDs run only when explicitly requested. Only when free SSN stalls at a sharp LIB corner or active ceiling does fast-bounce activate \eqref{eq:s_evt}--\eqref{eq:recursive_leff} for that single step, bounce cleanly onto the descending branch, and certify landing via a free Box-MCP corrector and independent unit-gain KKT audit $\epsilon_{\mathrm{KKT},g} = |\midop(Q_g-Q_{\max,g}, |V_g|-V_{\mathrm{set},g}, Q_g-Q_{\min,g})|$.

\subsection{Synchronized Tree Sweeps and Pure-Matrix Recursive DCPF}
\label{sec:cond_dcpf}

Across a $D$-level hierarchy, each outer Newton step broadcasts $(v_{\Gamma_k}, \sigma_r, \lambda_k)$ top-down, condenses \eqref{eq:subdomain_multi_rhs}--\eqref{eq:subdomain_schur} bottom-up, and applies a \emph{single} positivity-guarded damping factor $\eta \in (0,1]$ top-down so parent and child states advance along the exact global Newton direction.

Cold-starting real European TSO--DSO grids from a flat $1.0\angle 0^\circ$ profile poses an additional challenge: HV/MV substations commonly introduce $150^\circ$ ($\mathrm{Yd5}$) vector-group phase shifts that cause flat-start AC Newton--Raphson to diverge, yet a modular host solver should not inspect internal child transformer records. We derive an exact recursive DC power-flow (DCPF) initializer directly from the compiled complex admittance entries $(Y_{ij}, Y_{ji})$ of $\bm{Y}_{\mathrm{host}}$ and active ties:

\begin{proposition}[Unambiguous Pure-Matrix Phase-Shift Extraction]
\label{prop:dc_phi}
For any symmetric-magnitude inductive branch ($x_s > 0$) stamping off-diagonal entries $Y_{ij} = -(y_s/t)e^{+j\phi_{ij}}$ and $Y_{ji} = -(y_s/t)e^{-j\phi_{ij}}$ with $\phi_{ij}\in(-\pi,\pi)$, let $b_{ij} = \tfrac{1}{2}(|Y_{ij}|+|Y_{ji}|)$. If $|Y_{ij}-Y_{ji}| \le 10^{-11} b_{ij}$ (zero-shift lines and series capacitors), set $\phi_{ij} = 0$; otherwise, $\phi_0 = \tfrac{1}{2}\arg(Y_{ij} Y_{ji}^*)$ determines $\phi_{ij}$ modulo $\pi$, and testing the inductive half-plane resolves $+150^\circ$ vs.\ $-30^\circ$ uniquely:
\begin{equation}
  \phi_{ij} =
  \begin{cases}
    \phi_0, & \operatorname{Im}\!\big((-Y_{ij}) e^{-j\phi_0}\big) \le 0, \\
    \mathrm{wrap}_\pi(\phi_0 + \pi), & \text{otherwise},
  \end{cases}
  \label{eq:dc_phi_extract}
\end{equation}
yielding $P_{i\to j} = b_{ij}(\theta_i - \theta_j - \phi_{ij})$ (an exact $\pm 180^\circ$ shift yields symmetric $Y_{ij}=Y_{ji}=+y_s/t$ and requires branch metadata to distinguish from an unshifted series capacitor).
\end{proposition}

In zero-Slack grids, each angle-droop GFM converter stamps spring conductance $g_{\mathrm{droop}} = (X_f + k_p)^{-1}$ onto the DC Laplacian ($B_{ii}^{\mathrm{dc}} \mathrel{+}= g_{\mathrm{droop}}$, $p_i^{\mathrm{dc}} \mathrel{+}= g_{\mathrm{droop}}(\delta_{\mathrm{ref}} + k_p P_{\mathrm{ref}})$), and bottom-up DC Schur condensation initializes all $D$ levels before recovering angles top-down. On continental transmission grids where an uncompensated single-slack DC solution concentrates network losses onto one reference bus and drives wide angle spreads, distributing the excess slack residual proportionally across non-slack generators before the first AC iteration keeps initial branch angle differences within the AC Newton basin of attraction.

\subsection{Zero-DOF Boundaries, Autonomous Islanding, and Frozen-Schur Tiers}
\label{sec:cond_tiers}

Two interactive corner cases are handled cleanly: when all host buses are statically clamped ($n_0 = 0$, e.g., single-machine infinite-bus tests), the host broadcasts boundary voltages at zero solve cost while 1-port elements still solve local nonlinear limits; when tie switches open, each subnetwork updates a three-state status from its active tie count $\sum_r \sigma_r$ and internal angle-reference presence—grid-connected ($\sum_r\sigma_r \ge 1$), energized island ($\sum_r\sigma_r = 0$ with an internal GFM or angle reference, solving autonomously), or blackout island (passive island set to $V = 0$ without singular LU).

When modifying equipment inside one city, switching external subnetworks among three fidelity tiers requires zero matrix rebuilds:
\begin{itemize}
  \item \emph{Tier~0 (Fixed-Injection / Frozen-$V$)}: $S_{\Gamma_k} \equiv S_{\Gamma_k}^{\mathrm{ref}}$ ($\bm{D}_{\Gamma\Gamma}^{(k)} \equiv \bm{0}$), incurring $O(\|\Delta v_{\Gamma_k}\|)$ error.
  \item \emph{Tier~1 (Frozen-Schur Equivalent)}: caches base-case $(v_{\Gamma_k}^{\mathrm{ref}}, S_{\Gamma_k}^{\mathrm{ref}}, \bm{D}_{\Gamma\Gamma}^{(k),\mathrm{ref}})$ and evaluates the affine response in $O(b_k^2)$ with \emph{zero internal child solves}:
  \begin{equation}
    S_{\Gamma_k}^{\mathrm{T1}}(v_{\Gamma_k}) = S_{\Gamma_k}^{\mathrm{ref}} + \bm{D}_{\Gamma\Gamma}^{(k),\mathrm{ref}}(v_{\Gamma_k} - v_{\Gamma_k}^{\mathrm{ref}}).
    \label{eq:tier1_frozen_schur}
  \end{equation}
  \item \emph{Tier~2 (Live Substructure)}: full condensation ($<10^{-12}$).
\end{itemize}

\begin{proposition}[Quadratic Accuracy of Tier~1 Frozen-Schur]
\label{prop:tier1_error}
Whenever $S_{\Gamma_k}^\star(v_{\Gamma_k})$ is $C^2$-smooth without internal limit switching, \eqref{eq:tier1_frozen_schur} is its exact first-order Taylor expansion ($\bm{D}_{\Gamma\Gamma}^{(k),\mathrm{ref}} = \partial S_{\Gamma_k}^\star/\partial v_{\Gamma_k}$), giving strictly second-order truncation error $\|S_{\Gamma_k}^{\mathrm{T1}}(v_{\Gamma_k}) - S_{\Gamma_k}^{\star}(v_{\Gamma_k})\| = O(\|v_{\Gamma_k} - v_{\Gamma_k}^{\mathrm{ref}}\|^2)$.
\end{proposition}

When $\|\Delta v_{\Gamma_k}\|_\infty > \tau_{\mathrm{thaw}}$, unfreezing a Tier~1 equivalent returns directly to exact Tier~2 ($0.000$ error) in 1--2 polish iterations with zero symbolic rebuild.

\section{Numerical Case Studies and Validation}
\label{sec:cases}

\subsection{Experimental Setup and Flat Reference Oracle}
\label{sec:cases_setup}

All benchmarks run in an open-source Rust implementation~\cite{rustpower} (single-threaded release build, Intel Core~i7-10700K at 3.80\,GHz) using SuiteSparse~KLU~\cite{davis2010klu} with pure-Rust \emph{faer} cross-checks ($\|\bm{F}\|_\infty < 10^{-11}$\,p.u.). Each case is audited against pandapower~3.5.4~\cite{thurner2018pandapower} and an uncondensed flat reference network that materializes all internal apparatus and subnetwork buses monolithically. Every element family executes through a decoupled five-stage loop (validation, one-time symbolic factorization, local condensation, device-agnostic linear solve, and synchronized recovery), preserving constant Jacobian sparsity across switching and limit changes.

\begin{figure*}[!t]
  \centering
  \includegraphics[width=0.69\textwidth]{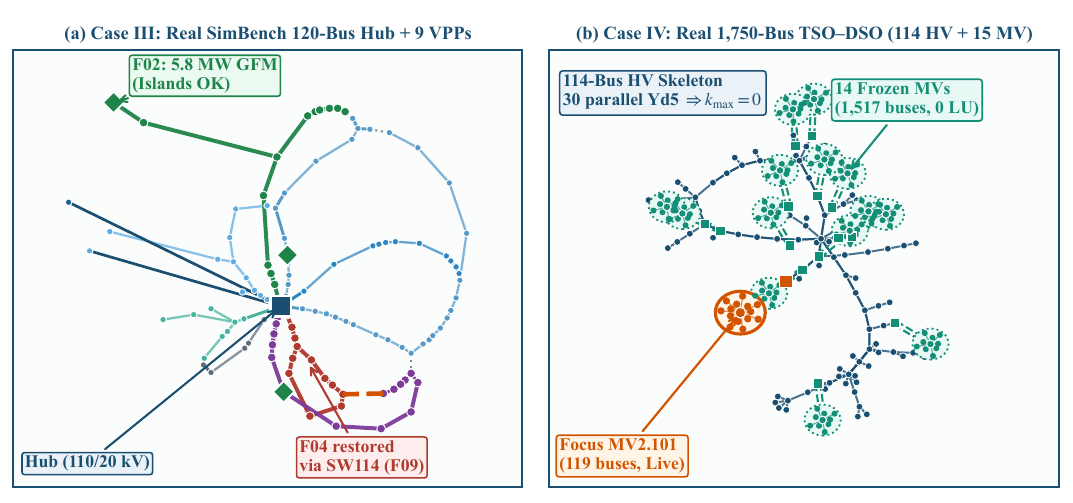}
  \caption{Cases~III and~IV (SimBench~2034 topologies): (a)~Case~III 120-bus MV city split into 9 feeders (4 BESS diamonds, GFM islanding on F02, live restoration via SW114); (b)~Case~IV 1{,}750-bus TSO--DSO grid (30 parallel $150^\circ$ Yd5 ties, $\text{HV } k_{\max}{=}0$) solving MV2.101 live while freezing 14 cities (86.7\%) via Tier~1.}
  \label{fig:simbench_cases}
\end{figure*}

\subsection{Case~I: Device Elements, Zero-Slack Droop, and GFM VSC Sharing}
\label{sec:case1}

Encapsulating internal nodes introduces zero modeling approximation relative to the flat reference network: generalized $\pi$-branches ($x{<}0$, asymmetric $y_{ft}{\neq}y_{tf}$) and three-winding transformers (including exact zero-impedance windings via \eqref{eq:trafo3w_y3}) match to $<10^{-14}$\,p.u.; single-machine infinite-bus tests ($n_0{=}0$) solve single-unit GSU plants and current-clamped VSCs (50\,MW / 15\,MVAr) to $<10^{-11}$\,p.u.; and multi-unit star plants and SoC-bounded IEEE~1547 storage match the flat reference to $<10^{-13}$\,p.u.\ identically under global assembly and Dual-Kron condensation.

Replacing fixed Slack clamps on IEEE~39 (Bus~30) and IEEE~118 (Bus~68) with angle-droop GFM sources validates Remark~\ref{rem:slackless_droop}: (i)~shrinking $X_g$ from $10^{-1}$ to $10^{-5}$\,p.u.\ ($k_p{=}0$) converges at $O(X_g)$ to the fixed-angle Slack solution ($\theta_s: -29.756^\circ\to -0.0040^\circ$ on IEEE~39; $2.955^\circ\to 29.997^\circ$ on IEEE~118) with gauge-invariant parity $\le 5.07\times 10^{-15}$ and global/Kron parity $\le 7.80\times 10^{-15}$; (ii)~ramping IEEE~39 load ($E{=}1.08$, $X_g{=}0.035$, $k_p{=}0.02$) tracks $P_g{=}678.24\to 1{,}058.21$\,MW, $|V_s|{=}0.9590\to 0.8774$\,p.u., $\Delta\delta{=}13.47^\circ\to 23.54^\circ$, and synchronizing stiffness $K_S{=}28.12\to 24.17$\,p.u.\ until pull-out at $\alpha_{\max}{=}1.06$ (whereas a fixed Slack solves past $\alpha{=}1.15$); and (iii)~two GFM sources on IEEE~118 ($k_p{=}0.02, 0.04$) share a $+5\%$ load increase ($\Delta P_1{=}+148.59$\,MW, $\Delta P_2{=}+63.23$\,MW) with droop residuals $\le 1.11\times 10^{-16}$.

To validate the consistent-tangent GFM VSC model \eqref{eq:vsc_ac_dc}--\eqref{eq:vsc_weff} and Remark~\ref{rem:vsc_d_axis}, Table~\ref{tab:vsc_gfm_sharing} evaluates a 220\,kV pure-inverter island (zero synchronous generators) with two lossy GFM converters ($R_f{=}R_{\mathrm{loss}}{=}P_0{=}0.005$, $X_f{=}0.06$, $B_f{=}0.05$\,p.u., preset weights $w_1{=}2, w_2{=}1$, PCC targets $1.02$ and $1.01$\,p.u.) feeding Bus~3 over unequal 25\,km and 35\,km lines. Across all seven regimes, symbolic factorization runs only once: (i)~in interior discharge ($180{+}j60$\,MVA) and renewable-surplus auto-charging ($-120$\,MW), both converters share active power in exact $2{:}1$ ratio with $w_1^{\mathrm{eff}}{=}2.0000$ and $\partial Q_1/\partial\rho{=}0$; (ii)~under decoupled $d$-axis DC clamping at $P_{\mathrm{dc},\max,1}{=}80$\,MW ($P_1{=}77.94$\,MW after $2.06$\,MW converter loss) or charge inhibition $P_{\mathrm{dc},\min,1}{=}0$ ($P_1{=}-0.91$\,MW AC loss draw), $w_1^{\mathrm{eff}}\to 0$ and $\partial Q_1/\partial\rho{=}0$ in 3 iterations while PCC regulation holds $|V_1|{=}1.0200$\,p.u.\ exactly and GFM~2 absorbs the remainder ($102.15$\,MW / $-119.01$\,MW); and (iii)~under $240{+}j140$\,MVA load with $I_{\max,1}{=}1.60$\,p.u., where active and reactive currents share the semiconductor bridge, switching local KKT priority among active-priority, angle-preserving, and reactive-priority reshapes both $w_1^{\mathrm{eff}}$ ($1.6694 \to 0.0751 \to 0.0031$) and the cross-coupling $\partial Q_1/\partial\rho$ ($-22.026 \to -0.3717 \to -0.0025$) without rebuilding the host matrix. In a companion mixed island pairing one synchronous governor ($w_{\mathrm{sync}}{=}3$) with a distant GFM converter ($P_{\mathrm{ref}}{=}100$\,MW, $w_{\mathrm{gfm}}{=}6$, 80\,km line, $400{+}j100$\,MVA load), both share the same $\rho$ in 2 iterations ($P_{\mathrm{gfm}}{=}300.08$\,MW, $v{=}1.0000$\,p.u., $w_{\mathrm{gfm}}^{\mathrm{eff}}{=}6.0000$).

\begin{table}[!t]
\centering
\scriptsize
\caption{Case~I: Pure-GFM VSC Island Sharing \& Consistent Tangent (0 Rebuilds)}
\label{tab:vsc_gfm_sharing}
\renewcommand{\arraystretch}{1.06}
\setlength{\tabcolsep}{1.9pt}
\begin{tabular}{@{}lrrrrrr@{}}
\toprule
\textbf{Regime ($w_1{=}2, w_2{=}1$)} & \textbf{It.} & \textbf{$P_1$} & \textbf{$P_2$} & \textbf{$|V_1|$} & \textbf{$w_1^{\mathrm{eff}}$} & \textbf{$\partial Q_1/\partial\rho$} \\
\midrule
1. Load $180{+}j60$ (interior) & 3 & $120.06$ & $60.03$ & $1.0200$ & $2.0000$ & $0.0000$ \\
2. Cap $P_{\mathrm{dc},\max,1}{=}80$\,MW & 3 & $77.94$ & $102.15$ & $1.0200$ & $0.0000$ & $0.0000$ \\
3. Surplus $-120$\,MW (charge) & 3 & $-79.96$ & $-39.98$ & $1.0200$ & $2.0000$ & $0.0000$ \\
4. No-charge $P_{\mathrm{dc},\min,1}{=}0$ & 3 & $-0.91$ & $-119.01$ & $1.0200$ & $0.0000$ & $0.0000$ \\
5a. $I_{\max}{=}1.60$ (active-prio.) & 5 & $160.09$ & $80.05$ & $1.0034$ & $1.6694$ & $-22.026$ \\
5b. $I_{\max}{=}1.60$ (angle-pres.) & 6 & $157.77$ & $82.36$ & $1.0059$ & $0.0751$ & $-0.3717$ \\
5c. $I_{\max}{=}1.60$ (reactive-prio.) & 5 & $101.95$ & $138.19$ & $1.0178$ & $0.0031$ & $-0.0025$ \\
\bottomrule
\end{tabular}
\end{table}

\subsection{Case~II: Multi-Level Subnetworks, Islanding, and Frozen-Schur}
\label{sec:case2}

\emph{1) Recursive Composition \& Tie Interchange:} A 220\,kV transmission grid coupled to two slackless VPPs—a 1-port radial VPP (three-winding transformer with $x_2{<}0$, 2-unit star plant, 10\,MW storage) and a 2-port meshed VPP (zero-impedance winding $z_3{=}0$, current-limited VSC, $Q$-limited generator, and cross-area voltage control holding parent Bus~2 at $1.015$\,p.u.)—plus a three-level nested hierarchy ($b{=}2$ ties per cut) all match the flat reference to $<10^{-12}$\,p.u.\ (Theorem~\ref{thm:equivalence}). Under autonomous DSO tie scheduling, a 2-tie VPP with an 8\,MW BESS ($\mathrm{SoC}_0{=}0.80$) holds net export at $25.000$\,MW (steps 0--2) and retargets live to $30.000$\,MW (steps 3--5) within $<10^{-8}$\,MW error with zero recompilation or symbolic rebuilds.

\emph{2) Zero-Slack Tearing \& Live $N{-}2$ Islanding:} Tearing zero-Slack IEEE~39 (2-way, 9 ties) matches the untorn grid to $6.52\times 10^{-15}$ (and $2.89\times 10^{-15}$ after a live tie outage, zero symbolic rebuilds); IEEE~118 2-way (29 ties) and 4-way (91 ties) match to $8.32\times 10^{-15}$ and $9.68\times 10^{-15}$. Opening both ties ($N{-}2$) transitions GFM-backed subgrids directly into energized island operation ($1.15\times 10^{-15}$), while passive islands de-energize cleanly ($V{=}0$) and re-synchronize upon reclosure ($1.03\times 10^{-15}$) without matrix rebuilds.

\begin{table}[!t]
\centering
\scriptsize
\caption{Case~II: IEEE~118 Localized Accuracy (20 Local / 92 Frozen Buses)}
\label{tab:ieee118_tiers}
\renewcommand{\arraystretch}{1.08}
\setlength{\tabcolsep}{3.4pt}
\begin{tabular}{@{}rrrr@{}}
\toprule
\textbf{$\Delta P$ (MW)} & \textbf{Fixed-$V$ $|\Delta V|$} & \textbf{Frozen-Schur $|\Delta V|$} & \textbf{Gain} \\
\midrule
$+29.0$  & $5.581\times 10^{-2}$ & $1.947\times 10^{-4}$ & $\mathbf{286.6\times}$ \\
$+58.0$  & $1.122\times 10^{-1}$ & $7.933\times 10^{-4}$ & $141.4\times$ \\
$+145.0$ & $2.843\times 10^{-1}$ & $5.351\times 10^{-3}$ & $53.1\times$ \\
$+580.0$ & $1.224\times 10^{0}\phantom{^{-}}$  & $1.568\times 10^{-1}$ & $7.8\times$ \\
\midrule
\multicolumn{4}{@{}l@{}}{\scriptsize Unfreeze: $\mathbf{0.000}$ err (0 rebuild). 200-MC: \textbf{64.53\,ms} vs.\ 278.24\,ms (\textbf{4.31$\times$}).} \\
\bottomrule
\end{tabular}
\end{table}

\emph{3) Localized Frozen-Schur (IEEE~118):} Perturbing a 20-bus pocket while freezing 92 external buses confirms Proposition~\ref{prop:tier1_error} (Table~\ref{tab:ieee118_tiers}): doubling $\Delta P$ ($+29\to +58$\,MW) scales Tier~1 error by $4.07\approx 2^2$ ($286.6\times$ below Tier~0), unfreezing restores $0.000$ error without rebuilding $\Ybus$, and a 200-scenario local Monte Carlo runs $4.31\times$ faster ($64.53$\,ms vs.\ $278.24$\,ms).

\subsection{Case~III: Interactive Reconfiguration on a 120-Bus Distribution Hub}
\label{sec:case3}

On the SimBench~2034 semi-urban MV benchmark (120 buses, $150^\circ$ Yd5 substation, 9 feeders, 7 open ring-ties; Fig.~\ref{fig:simbench_cases}(a))~\cite{meinecke2020simbench}, the flat GFEM model matches pandapower to $1.892\times 10^{-12}$\,p.u.\ (4 iterations), and a 96-step (24-h) zero-Slack time series with 4 MV BESS (2.45--5.80\,MW) finishes in $56.34$\,ms ($0.587$\,ms/step, avg.\ $2.33$ iterations, zero symbolic rebuilds). Splitting the city into its HV/MV hub plus 9 plug-in feeders reproduces the flat solution to $1.889\times 10^{-12}$ ($k_{\max}{=}26$): opening feeder F04 de-energizes its 13 passive buses ($V{=}0$); closing ring-tie SW114 back-feeds F04 via F09 to $8.875\times 10^{-12}$ vs.\ pandapower (zero rebuilds across all 10 subnetworks); and opening F02 islands its 5.8\,MW GFM BESS autonomously ($|V|\in[1.0070,1.0091]$\,p.u.) before reclosure ($7.331\times 10^{-15}$).

\subsection{Case~IV: 1{,}750-Bus TSO--DSO Grid with 15 Compositional Cities}
\label{sec:case4}

On the SimBench~2034 HV--MV mixed benchmark (114-bus 110\,kV HV grid plus 15 MV cities totaling 1{,}750 buses, 30 parallel $150^\circ$ Yd5 transformers, 112 open ties; Fig.~\ref{fig:simbench_cases}(b))~\cite{meinecke2020simbench}, the base $\Ybus$ matches pandapower to $3.640\times 10^{-13}$. Across Day-180 snapshots ($-441.5$\,MW midday export, $+155.9$\,MW evening peak), Proposition~\ref{prop:parallel_tie} folds all 30 parallel transformers into Channel~A, achieving $\text{HV } k_{\max}{=}0$, zero symbolic rebuilds, and $\le 5.30\times 10^{-13}$ parity vs.\ the flat 1{,}750-bus model (Table~\ref{tab:simbench1750_bench}).

\begin{table}[!t]
\centering
\scriptsize
\caption{Case~IV: 1{,}750-Bus SimBench~2034 TSO--DSO Verification (KLU)}
\label{tab:simbench1750_bench}
\renewcommand{\arraystretch}{1.06}
\setlength{\tabcolsep}{2.2pt}
\begin{tabular}{@{}lcccl@{}}
\toprule
\textbf{Scenario / Mode} & \textbf{It.} & \textbf{$k_{\max}$} & \textbf{$\max|\Delta V|$} & \textbf{Time / Note} \\
\midrule
1+15 base static & 6 & \textbf{0} & $5.30{\times}10^{-13}$ & 0 rebuilds \\
Day-180 12:00 / 18:00 & 4 & \textbf{0} & $\le 1.32{\times}10^{-13}$ & $-441.5$/$+155.9$\,MW \\
DCPF 1+15 ($1.0\angle 0^\circ$) & 4 & \textbf{0} & $3.07{\times}10^{-13}$ & $30{\times}150^\circ$ Yd5 \\
DCPF 0-Slack (3-Droop) & 4 & \textbf{0} & $<10^{-11}$ & $P_{\mathrm{tot}}{=}-2433$\,MW \\
MV2.101 $N{-}1$/$N{-}2$+Recl. & 3--4 & \textbf{0} & $\le 8.90{\times}10^{-13}$ & 119-bus blackout \\
\midrule
Flat 1{,}750 (single grid) & 4 & 0 & oracle & 1.624\,ms/solve \\
1+15 Tier~2 (16 live) & 4 & \textbf{0} & $8.82{\times}10^{-14}$ & 3.971\,ms/solve \\
\textbf{1+15 Tier~1 (14 frozen)} & \textbf{4} & \textbf{0} & $\mathbf{1.88{\times}10^{-9}}$ & \textbf{0.348\,ms (4.66$\times$)} \\
\bottomrule
\end{tabular}
\end{table}

From a cold $1.0\angle 0^\circ$ start (where uninitialized AC Newton--Raphson diverges), Proposition~\ref{prop:dc_phi}'s recursive DCPF converges flat, 1+15 composite, and 0-Slack 3-droop ($-2{,}433$\,MW) models in 4 iterations ($\le 3.27\times 10^{-13}$), while $N{-}1$/$N{-}2$ tripping and reclosure of city MV2.101 (119 buses) keep zero symbolic rebuilds across all 16 subnetworks. Focusing on MV2.101 and freezing the other 14 cities (1{,}517 buses, 86.7\%) via Tier~1 cuts raw solve latency from $1.624$\,ms (flat) and $3.971$\,ms (16 live) down to \textbf{0.348\,ms}—\textbf{4.66$\times$ faster than flat KLU} ($5.07\times$ on \emph{faer}, $11.40\times$ vs.\ Tier~2)—at $\mathbf{1.881\times 10^{-9}}$\,p.u.\ error under $+15$\,MW perturbation.

\begin{figure*}[!t]
  \centering
  \includegraphics[width=0.73\textwidth]{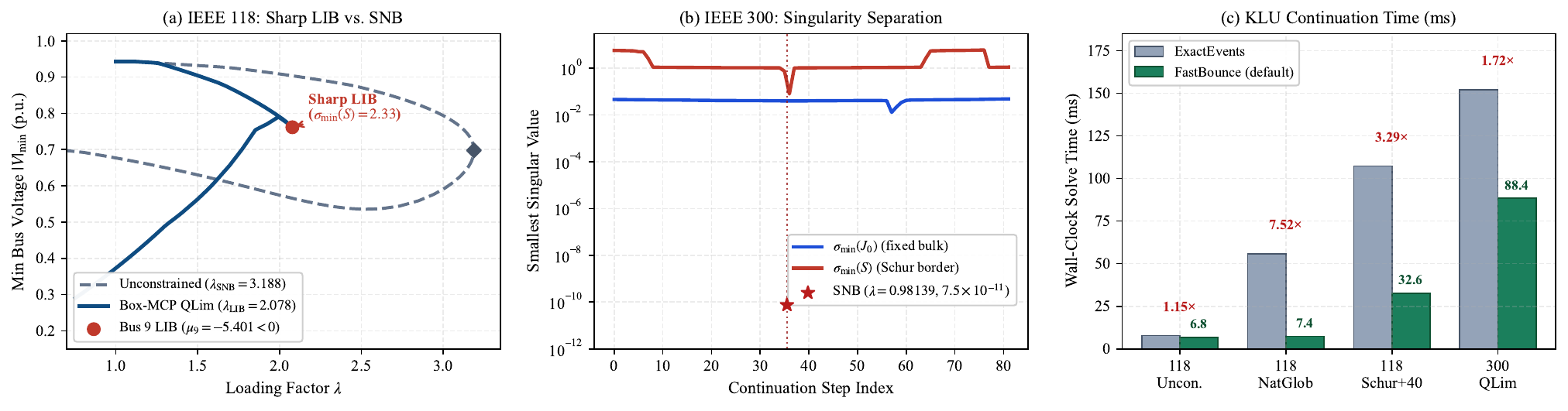}
  \caption{Case~V (IEEE~118 and IEEE~300 nonsmooth CPF, KLU/\emph{faer}, 0 rebuilds): (a)~IEEE~118 sharp Bus~9 LIB ($\lambda_{\mathrm{LIB}}{=}2.078$, $\mu_9{=}-5.401<0$) vs.\ unconstrained SNB ($3.188$); (b)~IEEE~300 singularity separation ($\sigma_{\min}(J_0){\approx}0.04$ vs.\ $\sigma_{\min}(S){=}7.53{\times}10^{-11}$ at SNB $0.981$); (c)~KLU fast-bounce vs.\ full-event runtime (up to $7.52\times$ faster).}
  \label{fig:nonsmooth_cpf_results}
\end{figure*}

\subsection{Case~V: Nonsmooth Event-Bordered CPF Across IEEE~118/300, Recursive Subnetworks, VSCs, and Storage}
\label{sec:case5}

We next validate Section~\ref{sec:cond_cpf}'s unified nonsmooth continuation across flat benchmarks, $D{=}2,3$ nested subnetworks, global assembly, and converter/storage limits with zero device-specific logic in the continuation core (Fig.~\ref{fig:nonsmooth_cpf_results}, Table~\ref{tab:nonsmooth_cpf}):
\begin{itemize}
  \item \emph{IEEE~118 Sharp LIB \& RVC}: Unconstrained CPF reaches SNB ($\lambda{=}3.18756$) in \textbf{6.82\,ms} (0 bisections). Under $Q$-limits, Bus~9 saturates at $\lambda{=}2.078143$ with well-conditioned $\sigma_{\min}(S){=}2.333$, yet \eqref{eq:mu_ratio} gives $\mu_9{=}\mathbf{-5.40100}<0$, bouncing onto the lower branch at unit-gain KKT $5.53\times 10^{-14}$ (then tracing 40 lower points with 24 $Q_{\max}$ releases and 12 $Q_{\min}$ entries; RVC also captures upper clamping at $1.776$ and release at $1.732$). Global assembly matches identically ($|\Delta\lambda^\star|{=}4.44\times 10^{-16}$) in \textbf{7.41\,ms} in fast-bounce mode (\textbf{7.52$\times$} faster than full event tracking; Schur+40 points runs \textbf{3.29$\times$} faster at 32.60\,ms).
  \item \emph{IEEE~300 Certified SNB}: $Q$-limited CPF traces 82 points from $\lambda{=}0.7$ past a certified smooth SNB at $\lambda{=}0.981393$ down to $0.40$ (max KKT $2.68\times 10^{-11}$), separating invariant $\sigma_{\min}(J_0){=}0.0397$ from $\sigma_{\min}(S){=}7.53\times 10^{-11}$ (Fig.~\ref{fig:nonsmooth_cpf_results}(b)) in \textbf{88.39\,ms} under KLU fast-bounce (0 SVDs when spectral tracking is disabled).
  \item \emph{Recursive $D{=}2,3$ Equivalence (Theorem~\ref{thm:recursive_lib})}: A sharp LIB ($\lambda^\star{=}1.145644, \mu{=}-0.625$) in the deepest leaf of 2- and 3-level subnetwork hierarchies matches the flat reference to $|\Delta\lambda^\star|\le 1.33\times 10^{-15}$, $|\Delta\mu|\le 1.79\times 10^{-14}$, tangent difference $\le 2.50\times 10^{-15}$, and lower-branch voltage difference $\le 5.55\times 10^{-16}$; parent--child multi-event switching satisfies $\|\Delta\bm{M}\|_\infty \le 6.66\times 10^{-15}$ with zero symbolic rebuilds at every level.
  \item \emph{Hardware Circles \& Active-Power Ceiling}: Under \eqref{eq:multi_lcp}, simultaneous VSC $I_{\max}/E_{\max}$ contact resolves to $\eta^\top w{=}3.50\times 10^{-17}$ (2nd-order defect ratio $3.9999$). Storage implicit circles separate active-priority ($\mu{=}0.0744$) from reactive-priority ($\mu{=}0.2551$) at $\lambda^\star{=}0.95245$, even near the pole $P{=}0.269999/0.27$ (defect $3.9999$; exact pole flags degeneracy cleanly). Distributed-slack exhaustion at $\lambda{=}1.2000$ halts cleanly at the active-power ceiling with zero false reactive LIBs despite a nearby PV bus only $0.0113$\,p.u.\ from $Q_{\max}$.
\end{itemize}

\begin{table}[!t]
\centering
\scriptsize
\caption{Case~V: Nonsmooth CPF Accuracy \& KLU Fast-Bounce Timings (0 Rebuilds)}
\label{tab:nonsmooth_cpf}
\renewcommand{\arraystretch}{1.04}
\setlength{\tabcolsep}{1.8pt}
\begin{tabular}{@{}lccl@{}}
\toprule
\textbf{Benchmark / Event} & \textbf{$\lambda^\star$} & \textbf{Cert.\ / Parity} & \textbf{KLU Fast-Bounce} \\
\midrule
IEEE~118 Uncon.\ SNB & $3.18756$ & 0 bisections & \textbf{6.82\,ms} ($0.17$/pt) \\
IEEE~118 QLim (Schur) & $2.07814$ & $\mu_9{=}-5.401$ & \textbf{32.60\,ms} (\textbf{3.29$\times$}) \\
IEEE~118 QLim (Global) & $2.07814$ & $\text{KKT }5.5{\times}10^{-14}$ & \textbf{7.41\,ms} (\textbf{7.52$\times$}) \\
IEEE~300 QLim SNB & $0.98139$ & $\sigma_{\min}(S){=}7.5{\times}10^{-11}$ & \textbf{88.39\,ms} (\textbf{1.72$\times$}) \\
\midrule
Rec.\ $D{=}3$ Deep LIB & $1.14564$ & $|\Delta\lambda^\star|{=}1.3{\times}10^{-15}$ & $|\Delta\mu|{=}6.7{\times}10^{-16}$ \\
Parent+Child Multi & $0.60000$ & $\|\Delta\bm{M}\|_\infty{=}6.7{\times}10^{-15}$ & exact support $\mathcal{A}$ \\
VSC Dual Circle & $0.83293$ & $\eta^\top w{=}3.5{\times}10^{-17}$ & 2nd-ord.\ $3.9999$ \\
Storage (near pole) & $0.95245$ & $\mu{=}0.074 / 0.255$ & SoC drift $=0$ \\
Dist.\ Slack Ceiling & $1.20000$ & Active ceiling & 0 false Q-LIB \\
\bottomrule
\end{tabular}
\end{table}

\subsection{Case~VI: Large-Scale Cold-Start Validation Up to 70{,}000 Buses}
\label{sec:case6}

To test Remark~\ref{rem:box_mcp} and loss-balanced DCPF cold-start at continental scale, Table~\ref{tab:continental_qlim} benchmarks 11 transmission grids from IEEE~118 through RTE/PEGASE up to the 70{,}000-bus synthetic ACTIVSg70k grid~\cite{birchfield2017synthetic} (DC-initialized cold start, $Q$-limits enforced, default $\gamma_i{=}\max(|B_{ii}|,1)$, static KLU). All 11 converge with zero KKT violations. Across the 10 pandapower benchmarks (IEEE~118 through RTE~6515 and PEGASE~9241), global assembly and Dual-Kron take identical iterations and agree within $\max|\Delta V|\in[6.12\times 10^{-15},\, 6.01\times 10^{-13}]$\,p.u. On ACTIVSg70k (3{,}542 of 5{,}895 generators binding: $Q^+{=}2{,}155$, $Q^-{=}1{,}387$; $|B_{ii}|/S_{\mathrm{true},i} > 200$ on GSU leaves), the adjacent-face rule converges in 11 iterations (1.65\,s, residual $4.81\times 10^{-10}$, 0 KKT violations) identically across $\gamma$-scale $\in\{1.0, 0.5, 0.2, 0.05\}$.

\begin{table}[!t]
\centering
\scriptsize
\caption{Case~VI: Cold-Start Q-Limited Transmission Benchmarks (Default $\gamma$, 0 KKT Violations)}
\label{tab:continental_qlim}
\renewcommand{\arraystretch}{1.04}
\setlength{\tabcolsep}{2.2pt}
\begin{tabular}{@{}lrrrrl@{}}
\toprule
\textbf{Benchmark Grid} & \textbf{Buses} & \textbf{It.} & \textbf{Glob.\ (ms)} & \textbf{Schur (ms)} & \textbf{Parity / Note} \\
\midrule
IEEE~118 & 118 & 5 & 4.9 & 1.5 & $6.12\times 10^{-15}$ \\
Illinois~200 & 200 & 8 & 2.9 & 4.1 & $6.05\times 10^{-14}$ \\
PEGASE~1354 & 1{,}354 & 5 & 11.5 & 7.7 & $5.56\times 10^{-14}$ \\
RTE~1888 & 1{,}888 & 7 & 17.2 & 12.6 & $4.94\times 10^{-13}$ \\
RTE~2848 & 2{,}848 & 8 & 20.2 & 26.5 & $3.44\times 10^{-13}$ \\
PEGASE~2869 & 2{,}869 & 7 & 22.9 & 24.5 & $4.68\times 10^{-13}$ \\
RTE~6470 & 6{,}470 & 7 & 66.4 & 89.6 & $5.94\times 10^{-13}$ \\
RTE~6495 & 6{,}495 & 9 & 78.6 & 78.2 & $5.24\times 10^{-13}$ \\
RTE~6515 & 6{,}515 & 7 & 49.5 & 66.3 & $5.91\times 10^{-13}$ \\
PEGASE~9241 & 9{,}241 & 7 & 107.3 & 125.7 & $6.01\times 10^{-13}$ \\
\textbf{ACTIVSg70k} & \textbf{70{,}000} & \textbf{11} & \textbf{1{,}651.0} & --- & \textbf{3{,}542 $Q$-lim, 0 KKT} \\
\bottomrule
\end{tabular}
\end{table}

\section{Conclusion}
\label{sec:conclusion}

This paper formulated steady-state AC power flow and nonsmooth continuation at the scale of physical devices and substructures rather than bus classifications. Treating every busbar as a passive KCL junction unifies branches, power plants, grid-forming VSCs, storage, and recursive subnetworks under one terminal constitutive law. For grid-forming converters in island-wide balancing, local semismooth KKT condensation exports the constraint-dependent effective sharing sensitivity $w_i^{\mathrm{eff}} = \partial P_i/\partial\rho$ and cross-coupling $\partial Q_i/\partial\rho$ directly to the global Jacobian without altering sparsity. Dual-channel condensation collapses parallel HV/MV ties to zero border dimension ($<10^{-12}$ global/Kron parity), adjacent-face box-complementarity stabilizes 70{,}000-bus cold starts (11 iterations, 1.65\,s, 3{,}542 reactive limits, 0 KKT violations), and event-bordered continuation resolves device limits and nested subnetwork LIBs ($10^{-16}$--$10^{-14}$ parity, $3.29\times$--$7.52\times$ faster in fast-bounce mode). Future work addresses frequency-coupled continuation and EMT/TSA co-simulation.

\bibliographystyle{IEEEtran}
\def\IEEEbibitemsep{0pt plus 0.2pt}
\bibliography{bib/gfem_pf}

\end{document}